\documentclass[aps,prl,reprint,superscriptaddress,amsmath,amssymb]{revtex4-2}
\usepackage{graphicx}
\usepackage{hyperref}
\newcommand{\R}{\mathbb R}
\newcommand{\N}{\mathcal N}
\begin{document}
\title{There is silence in the primes}
\author{Germ\'an Sierra}
\affiliation{Instituto de F\'{\i}sica Te\'orica, CSIC-UAM, Madrid, Spain}
\affiliation{Quantum Advanced Center Research, Madrid, Spain}
\begin{abstract}
We propose a quantum-measurement approach to the zeros of the Riemann zeta function and Dirichlet $L$ functions, in which arithmetic information is encoded in the detector rather than in the Hamiltonian. The universal reference dynamics is generated by the Berry--Keating dilation Hamiltonian, while normalizable arithmetic detectors exhibit dark spectral points that coincide exactly with the zeros on the critical line. The multiplicity of a zero governs the response at finite energy resolution, and certain deformations of the primes leave the dark points invariant. We propose a quantum Hall realization in which arithmetic zeros emerge from the suppression of coherent tunneling into an auxiliary quantum level. The measurement framework extends to zeta functions of curves over finite fields, providing an operational interpretation of the Hasse bound and a two-qubit realization for elliptic curves. A relativistic implementation with massless Dirac fermions in Rindler spacetime connects arithmetic spectral measures with the modular flow of the Minkowski vacuum, suggesting possible applications to probing near-horizon quantum entanglement.
\end{abstract}
\maketitle
\section{Introduction}
The Hilbert--P\'olya conjecture seeks a self-adjoint operator whose eigenvalues reproduce the ordinates of the nontrivial Riemann zeros. The connection between their statistics and random matrix theory \cite{Montgomery,Odlyzko,BGS} motivates this spectral viewpoint. Berry and Keating \cite{BerryKeating} proposed the dilation Hamiltonian $H=xp$, whose semiclassical quantization reproduces the smooth zero-counting function, while Connes \cite{Connes} interpreted the zeros through an absorption spectrum.

In our previous quantum Riemann--Siegel model \cite{QRH}, a two-channel dynamics, a heat operator and an arithmetic filter produce a coherent cancellation amplitude for a regularized zeta function. Its dark points need not coincide exactly with the original Riemann zeros. Here we retain the measurement viewpoint but dispense with the regularization and the two-channel filtering construction: a single dilation Hamiltonian and an elementary normalizable detector yield exactly the critical-line zeros of $\zeta(s)$. Changing the detector, rather than the Hamiltonian, extends the construction to nonprincipal Dirichlet $L$ functions. The result is independent of RH and GRH; their validity would make the representation exhaustive for the nontrivial zeros. The recent claimed proof of these conjectures \cite{Alpoge,RubinsteinOutline}, still subject to mathematical scrutiny, provides additional motivation.

We also study zero-preserving prime dilations and propose a quantum Hall realization of arithmetic silence through coherent tunneling. For curves over finite fields, a finite-dimensional reference dynamics gives an operational reformulation of the Hasse bound and a two-qubit circuit for elliptic curves. Relativistic and two-channel extensions are discussed in Appendices~\ref{app:rindler} and \ref{app:twochannel}.
\section{Universal reference dynamics}
By universal reference dynamics we mean a quantum dynamics that is independent of the arithmetic function under consideration. Different arithmetic functions are represented by different detectors acting on the same reference Hilbert space, with the same Hamiltonian and generalized eigenstates. Universality here refers to the family of arithmetic functions considered, rather than to arbitrary quantum systems.
Let $\mathcal H=L^2(\R_+,dx)$ and set $\hbar=1$. The reference Hamiltonian is the symmetrized $xp$ Hamiltonian of Berry and Keating \cite{BerryKeating}:
\begin{equation}
 H_0=-i(x\partial_x+1/2)=\tfrac12(xp+px).\label{eq:H0}
\end{equation}
The unitary map $(Uf)(y)=e^{y/2}f(e^y)$, $y=\log x$, transforms $H_0$ into $-i\partial_y$. This specifies a self-adjoint realization with purely absolutely continuous spectrum $\R$. Its generalized eigenfunctions are
\begin{equation}
 u_t(x)=\frac{x^{-1/2+it}}{\sqrt{2\pi}},\quad H_0u_t=tu_t.
\end{equation}
They are delta-normalized. For a normalized detector $D\in\mathcal H$, the rank-one projector $\Pi_D=|D\rangle\langle D|$ defines a Born measurement on normalizable states. Its spectral amplitude and density are
\begin{equation}
 A_D(t)=\langle D|u_t\rangle,\qquad \rho_D(t)=|A_D(t)|^2.
\end{equation}
Mellin Plancherel gives $\int\rho_D(t)dt=1$. The density is not a probability for a single generalized eigenstate. When the amplitude has a continuous representative, its zeros define dark spectral points.
\section{The Dirichlet eta detector}
The alternating Dirichlet series satisfies
\begin{align}
 \eta(s)&=(1-2^{1-s})\zeta(s),\\
 \Gamma(s)\eta(s)&=\int_0^\infty\frac{x^{s-1}}{1+e^x}\,dx,
 \qquad \Re s>0.
\end{align}
See Ref.~\cite{Titchmarsh} for these identities. The Fermi--Dirac kernel is bounded at zero and decays exponentially at infinity. Define
\begin{equation}
 g(x)=\frac1{1+e^x},\qquad D(x)=\frac{g(x)}{\N},\quad
 \N^2=\log 2-\tfrac12.
\end{equation}
The norm follows by integrating $g^2=g+g'$. For $s=1/2+it$,
\begin{equation}
 A_D(t)=\frac{\Gamma(s)(1-2^{1-s})\zeta(s)}{\sqrt{2\pi}\N}.\label{eq:eta}
\end{equation}
Neither prefactor vanishes in the open critical strip. Hence $A_D(t)=0$ if and only if $\zeta(1/2+it)=0$. The Mellin spectral representation alone would allow one to prescribe an arbitrary square-integrable amplitude and reconstruct a detector by inversion. The distinctive feature here is that the detector is specified directly by an elementary arithmetic kernel, without knowledge of the positions or multiplicities of the zeros. The same principle applies to the character kernels below. The zeros are predictions of the coherent response of these prescribed modes, not parameters used to tune the Hamiltonian or the detector. In logarithmic coordinates the detector is $e^{y/2}/[\N(1+\exp(e^y))]$, and the amplitude is its Fourier transform with positive exponential convention.
\section{Spectral density and finite resolution}
\begin{figure}[t]
\centering
\includegraphics[width=\columnwidth]{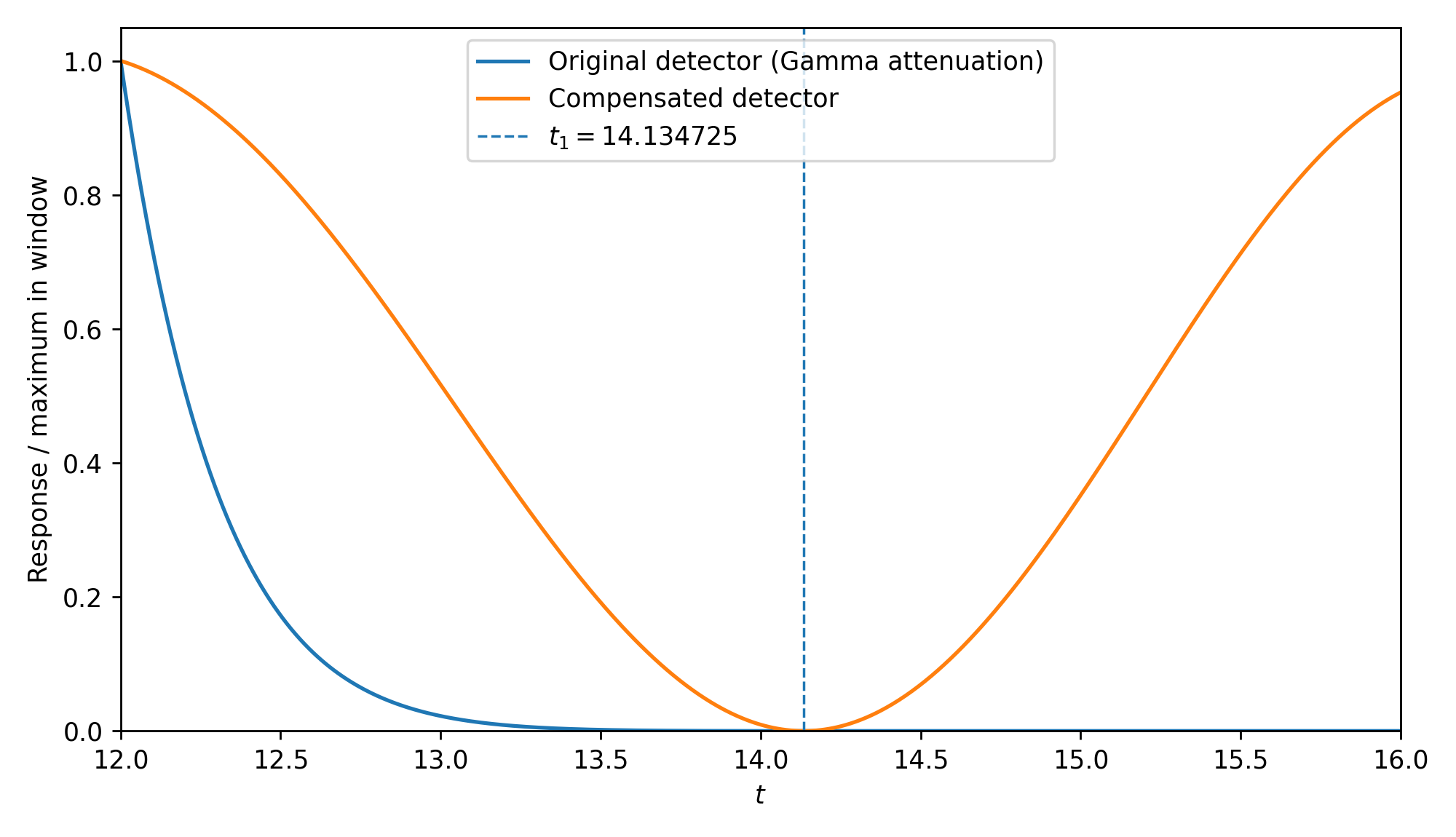}
\caption{Comparison of the spectral responses of the original and gamma-compensated eta detectors in the interval $I=[12,16]$, around the first Riemann zero $t_1=14.134725\ldots$. Each response is divided by its own maximum within the interval. Gamma compensation removes the exponential attenuation without changing the position of the arithmetic dark point.}
\label{fig:eta-compensation}
\end{figure}

The gamma reflection formula yields
\begin{equation}
 \rho_D(t)=\frac{|\eta(1/2+it)|^2}{2\N^2\cosh(\pi t)}.
\end{equation}
Normalization implies the sum rule
\begin{equation}
 \int_{\R}\frac{|\eta(1/2+it)|^2}{\cosh(\pi t)}dt=2\log2-1.
\end{equation}
At a zero $t_0$ of multiplicity $m$, write $A_D(t)=a_m(t-t_0)^m+O((t-t_0)^{m+1})$. The spectral weight in a symmetric window is
\begin{equation}
 \int_{t_0-\epsilon}^{t_0+\epsilon}\rho_D(t)dt=\frac{2|a_m|^2}{2m+1}\epsilon^{2m+1}+O(\epsilon^{2m+3}).
\end{equation}
For a normalized wave packet supported in that window, Cauchy--Schwarz bounds the detection probability by this weight. The gamma factor, however, suppresses the response exponentially at large $|t|$. This limitation can be addressed at the level of detector design. On a compact spectral interval $I$, let $P_I=E_{H_0}(I)=\mathbf{1}_I(H_0)$ be the orthogonal spectral projector of $H_0$ onto $I$, where $E_{H_0}$ is its projection-valued spectral measure. Thus $P_I$ retains only the spectral components with $t\in I$. Set
\begin{equation}
 D_I=\frac{m(H_0)^\dagger P_I D}{\|m(H_0)^\dagger P_I D\|},\qquad
 m(t)=\frac{1}{\Gamma(1/2+it)}.
 \label{eq:compensated}
\end{equation}
The multiplier is bounded on $I$ and the new detector is normalizable whenever the denominator is nonzero. Its amplitude is proportional to $\eta(1/2+it)$ on the interior of $I$, and its normalized density is $\rho_{D_I}(t)=\mathbf{1}_I(t)|\eta(1/2+it)|^2/\int_I|\eta(1/2+iv)|^2\,dv$. Figure~\ref{fig:eta-compensation} compares the original and compensated responses near the first Riemann zero. The compensation removes the exponential envelope and improves the relative contrast on both sides of the dark point.
 Including the additional inverse factor $(1-2^{1/2-it})^{-1}$ gives a detector whose normalized spectral density is exactly
\begin{equation}
 \rho_{\zeta,I}(t)=\frac{\mathbf{1}_I(t)|\zeta(1/2+it)|^2}{\int_I |\zeta(1/2+iv)|^2\,dv}.
 \label{eq:compdensity}
\end{equation}
The same gamma compensation applied to a character detector yields the analogous density with $\zeta$ replaced by $L(\cdot,\chi)$. The dark points and their multiplicities inside $I$ are unchanged. In contrast to the original detector, the redesigned mode has no exponential gamma envelope in this band. This is a redistribution of normalized spectral weight, not amplification of the original detector. Global compensation requires a separate square-integrability analysis.
\section{Dirichlet characters}
The Dirichlet $L$ function is defined by
\begin{equation}
 L(s,\chi)=\sum_{n\ge1}\frac{\chi(n)}{n^s},\qquad \Re s>1.
\end{equation}
A Dirichlet character modulo $q$ is a periodic, completely multiplicative function $\chi(n)$ that vanishes when $\gcd(n,q)>1$ and is a root of unity otherwise. The principal character equals one on all integers coprime to $q$; any other character is nonprincipal and satisfies $\sum_{a=1}^q\chi(a)=0$. For a nonprincipal character, define
\begin{equation}
 g_\chi(x)=\frac{\sum_{a=1}^q\chi(a)e^{-ax}}{1-e^{-qx}}.
\end{equation}
Since $\sum_a\chi(a)=0$, the numerator is $O(x)$ at zero and the kernel is bounded there. Exponential decay at infinity ensures $g_\chi\in\mathcal H$. Its Mellin transform is $\Gamma(s)L(s,\chi)$ for $\Re s>0$, by continuation from absolute convergence. The normalized detector $D_\chi=\overline{g_\chi}/\|g_\chi\|$ satisfies
\begin{equation}
 A_\chi(t)=\frac{\Gamma(1/2+it)L(1/2+it,\chi)}{\sqrt{2\pi}\|g_\chi\|}.
\end{equation}
For example, the real primitive characters $\chi_4$ and $\chi_8$ have values $(1,-1)$ on residues $(1,3)$ modulo four and $(1,-1,-1,1)$ on residues $(1,3,5,7)$ modulo eight, respectively, and vanish on even integers. The characters $\chi_4$ and $\chi_8$ are odd and even, respectively, in the sense that $\chi_4(-1)=-1$ and $\chi_8(-1)=+1$. Their associated detector profiles are $g_{\chi_4}(x)=1/(2\cosh x)$ and $g_{\chi_8}(x)=\sinh x/\cosh(2x)$, which, when extended to the full real line by these expressions, are even and odd functions of $x$, respectively. The same self-adjoint Hamiltonian~\eqref{eq:H0} works for both parities and for complex characters. Principal characters can instead be treated by multiplying the eta amplitude by their finite Euler factors using bounded spectral multipliers on the critical line, followed by normalization.
\section{Prime dilations and invariant silence}
The Euler product $L(s,\chi)=\prod_p(1-\chi(p)p^{-s})^{-1}$ holds for $\Re s>1$. The dilation $U_a=e^{iH_0\log a}$ acts as $U_af(x)=a^{1/2}f(ax)$. Thus $p^{-1/2}U_{1/p}$ has spectral multiplier $p^{-1/2-it}$. Formal Euler products on the critical line require care: absolute convergence there cannot be assumed.

Following Grosswald and Schnitzer \cite{GS}, choose modified primes $p^*$ with $p\le p^*\le p+K$ and $p^*\equiv p\pmod q$, for fixed $K$. For zeta one may also use $p_n\le p_n^*\le p_{n+1}$. Such modified primes, also known as starry primes, have been used in Refs.~\cite{LeClairMussardo,GarciaMartinEtAl}. The ratio
\begin{equation}
 \phi_\chi(s)=\prod_p\frac{1-\chi(p)p^{-s}}{1-\chi(p)(p^*)^{-s}}
\end{equation}
is holomorphic and nonzero for $\Re s>0$ under these hypotheses. The modified function is $L^*=\phi_\chi L$. On a compact spectral interval $I$, define $D_I=E_{H_0}(I)D_\chi$ and
\begin{equation}
 D_I^*=\phi_\chi(1/2+iH_0)^\dagger D_I.
\end{equation}
After normalization, the amplitude on the interior of $I$ is proportional to $\phi_\chi(1/2+it)A_\chi(t)$. The zeros and their multiplicities are unchanged. The same applies to the eta detector with the zeta deformation ratio. Global construction requires integrability of $|\phi_\chi|^2\rho_D$. The multiplier uses both original and modified arithmetic data; a direct modified-prime detector remains a separate problem. These deformations change the arithmetic periods without moving the dark points: the music may change, but the silence remains.
\section{Physical realization: Landau levels and arithmetic detectors}
The realization of the $xp$ Hamiltonian in a magnetic field proposed in reference \cite{SierraTownsend} provides a possible physical platform for the present measurement interpretation. Rather than seeking the Riemann zeros in the energy spectrum of the Hall system, we propose to detect them through the suppression of tunneling into an auxiliary quantum level.

Consider a two-dimensional electron gas in a perpendicular magnetic field $B$ and a saddle potential $V(x,y)=\lambda xy$, with $\lambda>0$. In the lowest Landau level (LLL) approximation, choose the field orientation so that the guiding-center coordinates obey
\begin{equation}
 [X,Y]=i\ell_B^2,\qquad \ell_B=\sqrt{\hbar/|eB|}.
\end{equation}
Subtracting the constant Landau energy, projection of the saddle potential gives
\begin{align}
 H_{\rm LLL}&=\frac{\lambda}{2}(XY+YX)\\
 &=\frac{\omega}{2}(XP_X+P_XX),\qquad
 P_X=\frac{\hbar Y}{\ell_B^2},\quad
 \omega=\frac{\lambda\ell_B^2}{\hbar}.
\end{align}
In the guiding-center representation $P_X=-i\hbar\partial_X$, so that $H_{\rm LLL}=\hbar\omega H_0$, with $\hbar\omega$ setting the physical energy scale of the dimensionless reference Hamiltonian $H_0$. The ideal dilation dynamics preserves the positive and negative $X$ sectors separately. On $X>0$, with an arbitrary length $L>0$, the delta-normalized modes are
\begin{equation}
 u_t^{(L)}(X)=\frac{(X/L)^{-1/2+it}}{\sqrt{2\pi L}},
 \qquad E=\hbar\omega t.
\end{equation}
The LLL approximation requires negligible Landau-level mixing, in particular $\lambda\ell_B^2\ll\hbar\omega_c$, where $\omega_c=|eB|/m$. The ideal unbounded saddle is an effective model; finite geometry and coupling to contacts must be treated separately.

For the eta detector, the desired guiding-center wave function is
\begin{equation}
 D_\eta^{(L)}(X)=\frac{\Theta(X)}{\sqrt L\,\N(1+e^{X/L})},
\end{equation}
where $\N^2=\log2-1/2$ and $\Theta$ is the step function. More generally, for a nonprincipal character,
\begin{equation}
 D_\chi^{(L)}(X)=\frac{\Theta(X)\overline{g_\chi(X/L)}}{\sqrt L\,\|g_\chi\|}.
\end{equation}
Both are normalized in the guiding-center Hilbert space. Their overlaps with $u_t^{(L)}$ reproduce the Mellin amplitudes derived above, independently of $L$.

To specify the physical mode, choose a Landau gauge consistent with the commutator above and the delta-normalized basis
\begin{equation}
 \varphi_X(x,y)=\frac{e^{-iXy/\ell_B^2}e^{-(x-X)^2/(2\ell_B^2)}}{\sqrt{2\pi^{3/2}\ell_B^3}}.
\end{equation}
The corresponding two-dimensional detector is
\begin{equation}
 \Phi_D(x,y)=\int_0^\infty dX\,D^{(L)}(X)\varphi_X(x,y).
\end{equation}
This expression specifies a coherent LLL mode, not a local electrostatic potential or a spatially resolved density measurement.

\textit{Spatial interference.---} To visualize the cancellation in real space, we use the even generalized Hall eigenstate of Ref.~\cite{SierraTownsend}, with the phase convention
\begin{equation}
 \psi_t^+(x,y)=\int_{\R}dX\,\frac{(|X|/L)^{-1/2+it}}{\sqrt{4\pi L}}\varphi_X(x,y).
\end{equation}
The detector has support only in the positive guiding-center sector. By the isometry of the LLL transform, the spatial overlap is therefore
\begin{align}
 F_t(x,y)&=\overline{\Phi_\eta(x,y)}\psi_t^+(x,y),\\
 \int_{\R^2}dx\,dy\,F_t(x,y)&=\frac{\Gamma(1/2+it)\eta(1/2+it)}{\sqrt{4\pi}\N}.
\end{align}
The factor $1/\sqrt{2}$ arises from the normalization of the even Hall state, since only its positive guiding-center component overlaps with the detector. At the first Riemann zero $t_1=14.1347251417\ldots$, the full-plane overlap vanishes.

\begin{figure*}[t]
\centering
\setlength{\tabcolsep}{0pt}
\begin{tabular}{@{}cccc@{}}
\includegraphics[width=.245\textwidth]{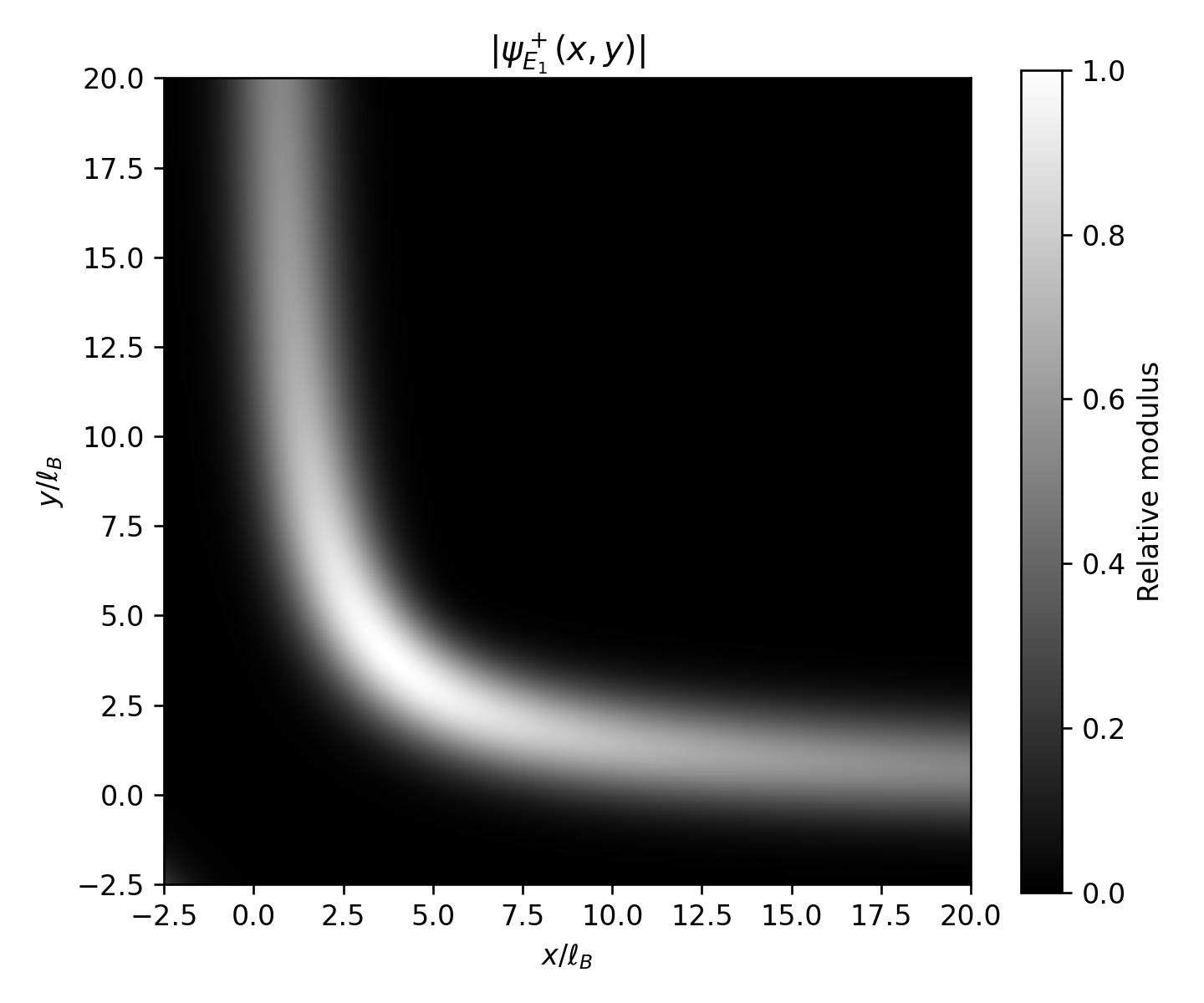}&
\includegraphics[width=.245\textwidth]{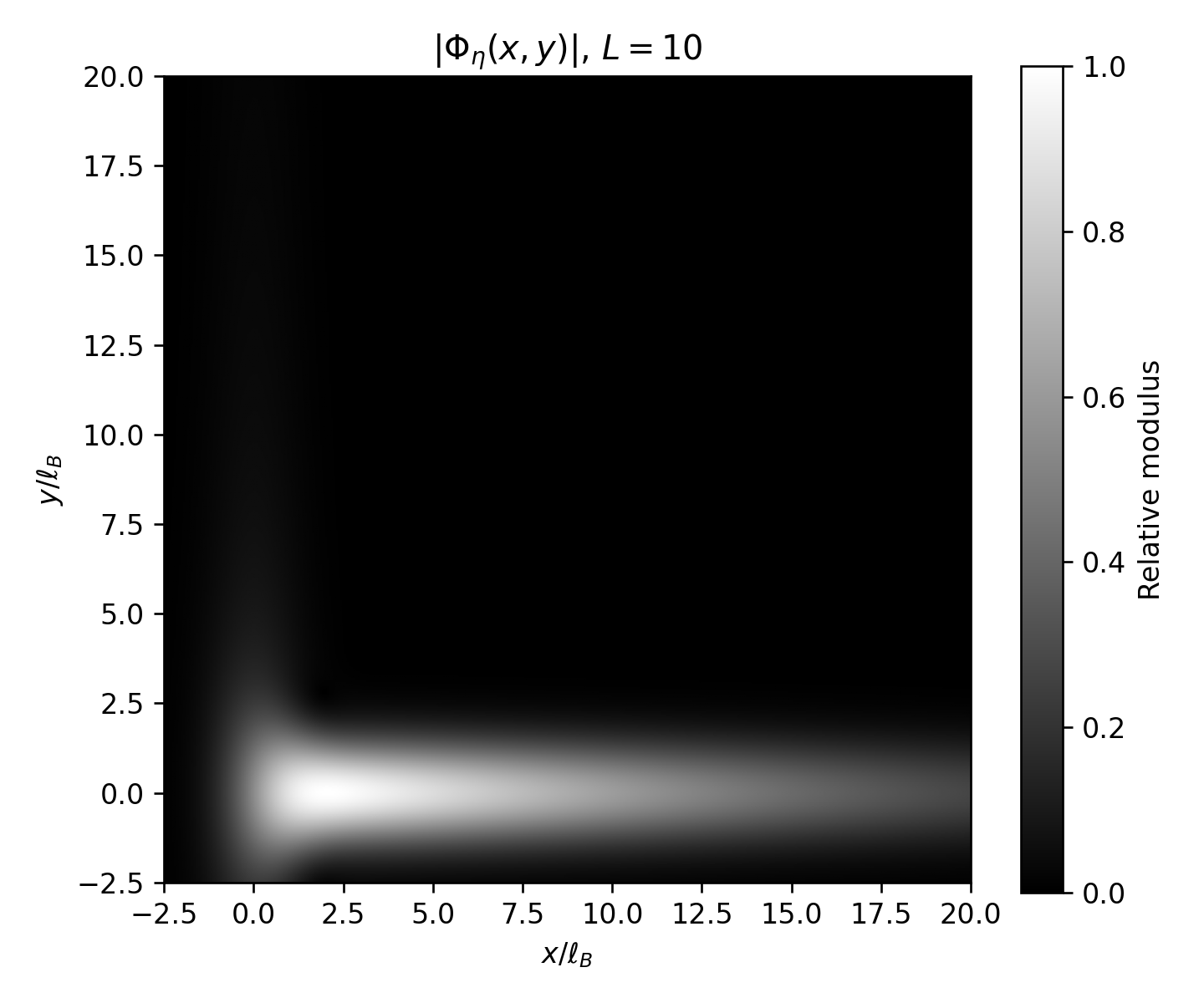}&
\includegraphics[width=.245\textwidth]{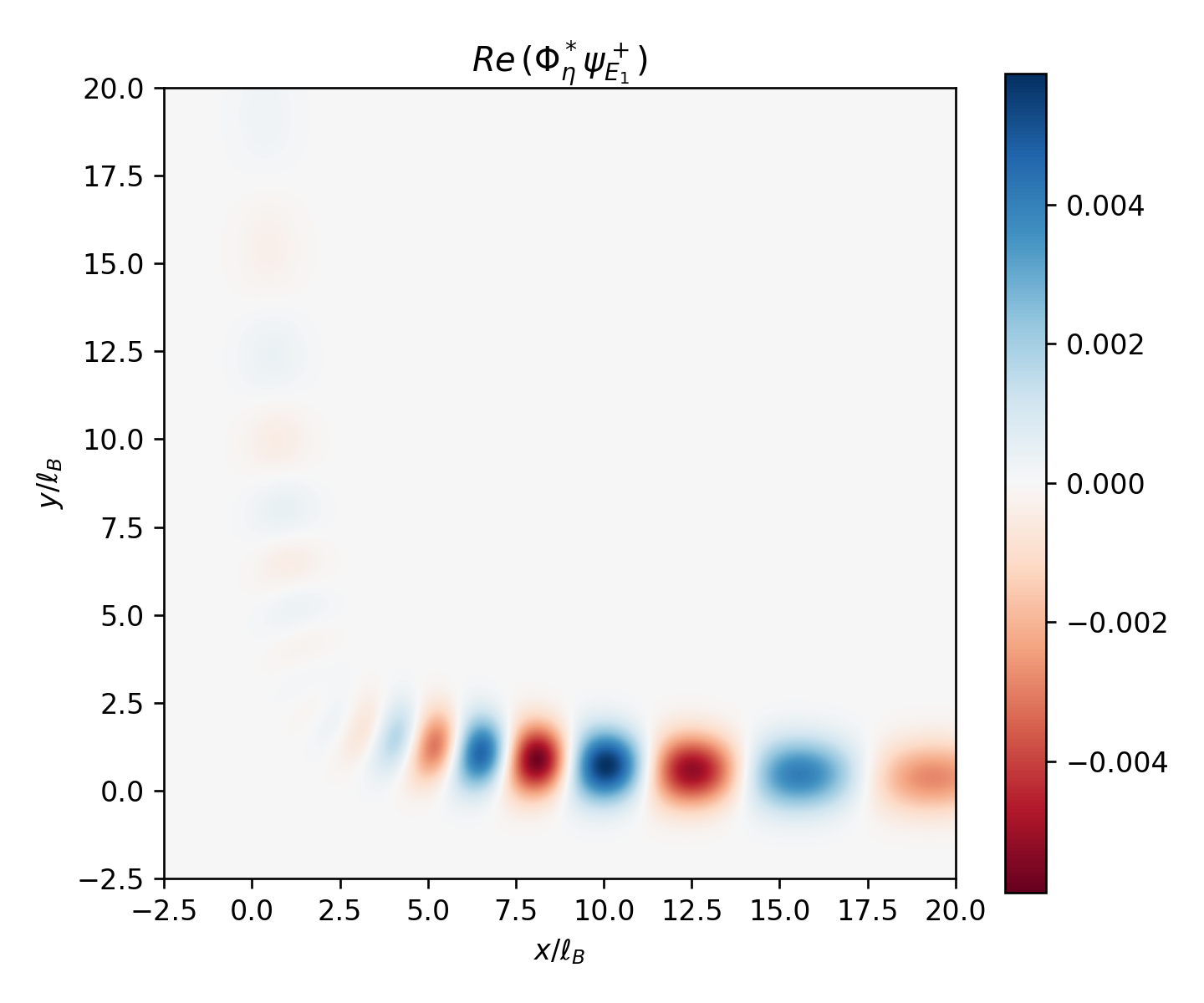}&
\includegraphics[width=.245\textwidth]{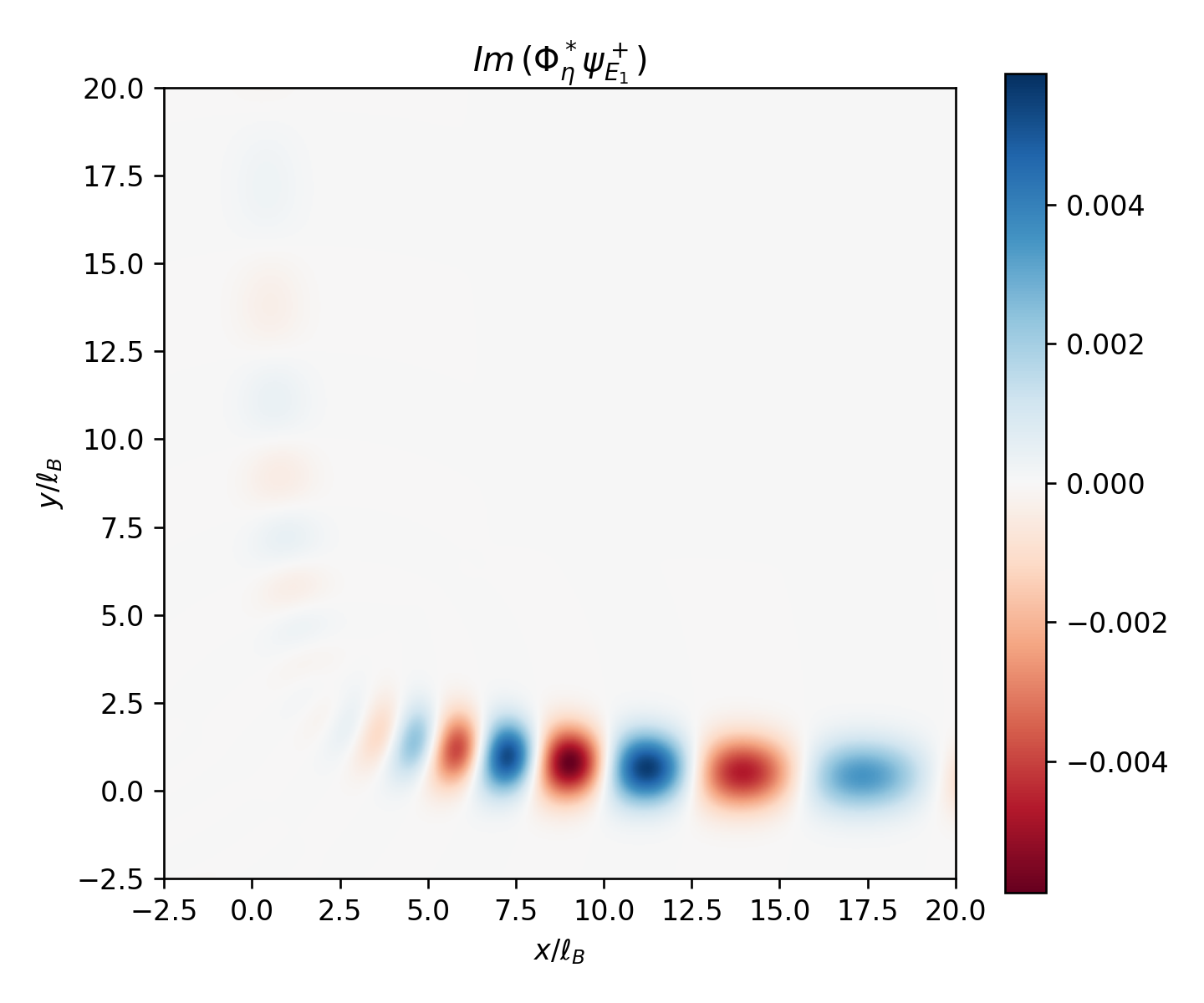}\\[-2pt]
(a)&(b)&(c)&(d)
\end{tabular}
\caption{Spatial origin of arithmetic silence at the first Riemann zero, for $L/\ell_B=10$ and $-2.5<x/\ell_B,y/\ell_B<20$. (a) Modulus of the even Hall eigenfunction at $E=\hbar\omega t_1$. (b) Modulus of the eta detector. Each modulus is scaled by its own maximum. (c) Real and (d) imaginary parts of $\ell_B^2 F_{t_1}$, with a common signed color scale: blue denotes positive contributions, red negative contributions, and white values near zero. The displayed region is finite; exact cancellation concerns the integral over the full plane.}
\label{fig:spatial-silence}
\end{figure*}

Figure~\ref{fig:spatial-silence} shows the Hall state concentrated near the classical hyperbola $xy=t_1\ell_B^2$ and the detector elongated along the positive $x$ axis. The alternating positive and negative lobes of the real and imaginary parts of $F_{t_1}$ illustrate coherent cancellation despite spatial overlap. The exact cancellation applies to the full plane, not to the finite region displayed. The product $F_t$ is invariant under a common gauge transformation.

Introduce an auxiliary level $|d\rangle$ of energy $\varepsilon_d$, for example a quantum dot, and a proposed coherent tunneling Hamiltonian
\begin{equation}
 H_{\rm int}=\tau|d\rangle\langle D^{(L)}|+\mathrm{h.c.}
\end{equation}
The transition matrix element is $\tau A_D(t)$. In the weak-coupling limit, the energy-resolved hybridization width (in energy units) is
\begin{equation}
 \mathcal G_D(E)=\frac{2\pi|\tau|^2}{\hbar\omega}
 \rho_D(E/\hbar\omega).
\end{equation}
Equation (30) follows from Fermi's golden rule, using the transition matrix element $\tau A_D(t)$ and the conversion from the dimensionless spectral parameter $t$ to the physical energy $E=\hbar\omega t$. The hybridization width is related to the transition rate by $\mathcal G_D(E)=\hbar W_D(E)$. At an arithmetic zero, the auxiliary level decouples on shell from the Landau continuum in the weak-coupling limit, despite the availability of continuum states at that energy.

An electron can tunnel between the quantum dot and the Landau plane in either direction, except at the arithmetic zeros, where coherent destructive interference suppresses the resonant tunneling amplitude.

A finite experimental energy resolution $\Delta E=\hbar\omega\epsilon$ (the half-width of the energy window) replaces the ideal hybridization width by an averaged response. For a uniform resolution window centered at $E_n=\hbar\omega t_n$,
\begin{equation*}
 \overline{\mathcal G}_{D,\epsilon}(E_n)=
 \frac{2\pi|\tau|^2}{\hbar\omega}\frac{1}{2\epsilon}
 \int_{t_n-\epsilon}^{t_n+\epsilon}\rho_D(t)\,dt.
\end{equation*}
Equation (10) then implies, at a zero of multiplicity $m$,
\begin{equation*}
 \overline{\mathcal G}_{D,\epsilon}(E_n)=
 \frac{2\pi|\tau|^2}{\hbar\omega}
 \frac{|a_m|^2}{2m+1}\epsilon^{2m}
 +O(\epsilon^{2m+2}).
\end{equation*}
In particular, a simple zero exhibits a quadratic suppression of the averaged hybridization width as the energy resolution improves.

The proposed realization requires coherent coupling to the spatially extended arithmetic detector mode rather than a generic local point contact.

A major practical limitation is the gamma attenuation: already near the first Riemann zero, $t\simeq14.1347$, the factor $e^{-\pi t}$ is of order $5\times10^{-20}$. The band-limited detector of Eq.~\eqref{eq:compensated} removes this envelope from the ideal hybridization within the selected band, with the normalization fixed by Eq.~\eqref{eq:compdensity} for the fully compensated zeta detector. The resulting contrast is governed by the arithmetic function itself rather than the gamma envelope. The microscopic synthesis of these modes, finite-size corrections, temperature, disorder and experimental resolution remain open issues. The Hall proposal is therefore a physical realization at the level of an effective Hamiltonian and a specified coupling, not an experimentally demonstrated device.

A two-channel extension based on the quantum spin Hall Hamiltonian of Bernevig and Zhang \cite{BernevigZhang} provides a possible platform for the quantum Riemann--Siegel model \cite{QRH}; see Appendix~\ref{app:twochannel}.

\section{Curves over finite fields and arithmetic dark states}
\label{sec:curves}
For a smooth projective geometrically connected curve $C/\mathbb F_q$ of genus $g\ge1$, let $N_n=\#C(\mathbb F_{q^n})$ denote the number of rational points of $C$ over the degree-$n$ extension $\mathbb F_{q^n}$ of $\mathbb F_q$, including points at infinity. Its zeta function is
\begin{equation}
 Z_C(u)=\exp\left(\sum_{n\ge1}\frac{N_n}{n}u^n\right)
 =\frac{P_C(u)}{(1-u)(1-qu)},\label{eq:curve1}
\end{equation}
where $P_C(u)=\prod_{j=1}^{2g}(1-\alpha_j u)$ and Weil's theorem gives $|\alpha_j|=\sqrt q$ \cite{Weil}. Write $P_C(z/\sqrt q)=\sum_{n=0}^{2g}b_nz^n$. In dimension $d=2g+1$, define
\begin{align}
 H&=\log q\sum_{n=0}^{2g}n|n\rangle\langle n|,\label{eq:curve2}
\\
 |\Psi(t)\rangle&=d^{-1/2}\sum_{n=0}^{2g}e^{-int\log q}|n\rangle,\label{eq:curve3}
\\
 |D_C\rangle&=\N_C^{-1}\sum_{n=0}^{2g}\overline{b_n}|n\rangle,
 \quad \N_C^2=\sum_n|b_n|^2.\label{eq:curve4}
\end{align}
The Hamiltonian depends only on $q$ and $g$, whereas the detector encodes the curve. The amplitude is
\begin{equation}
 \langle D_C|\Psi(t)\rangle=\frac{P_C(q^{-1/2-it})}{\sqrt d\N_C}.\label{eq:curve5}
\end{equation}
By Weil's theorem, all numerator zeros correspond to real dark points modulo $2\pi/\log q$. Both states are normalized, so the squared overlap is a probability.

\subsection{Elliptic curves and the Hasse bound}
\label{sec:qutrit}\label{sec:hasse}\label{sec:finite-operational}
For genus one, $P_C(u)=1-au+qu^2$, where $a=q+1-N_1$ and $N_1$ includes the point at infinity. The reference system is a qutrit and its detector is
\begin{equation}
 |D_C\rangle=\frac{|0\rangle-(a/\sqrt q)|1\rangle+|2\rangle}{\sqrt{2+a^2/q}}.\label{eq:curve6}
\end{equation}
Writing $\theta=t\log q$, the amplitude and probability are
\begin{align}
 A_C(t)&=\frac{e^{-i\theta}(2\cos\theta-a/\sqrt q)}{\sqrt{3(2+a^2/q)}},\label{eq:curve7}
\\
 p_C(t)&=\frac{(2\cos\theta-a/\sqrt q)^2}{3(2+a^2/q)}.\label{eq:curve8}
\end{align}
The dark-point equation $\cos\theta=a/(2\sqrt q)$ has real solutions precisely when the Hasse bound holds:
\begin{equation}
 |N_1-(q+1)|=|a|\le2\sqrt q.
 \label{eq:hasseapp}
\end{equation}
Strict inequality gives two simple amplitude zeros per period; equality gives one double zero. This is equivalent to the two Frobenius eigenvalues having modulus $\sqrt q$. For hypothetical real $a$ outside the bound, the detector is still normalizable but has no real dark points. Thus the construction reformulates the Hasse bound operationally, rather than proving it.

\subsection{An example over $\mathbb F_7$}
\label{sec:finite-example}
\begin{figure}[t]
 \centering
 \includegraphics[width=\columnwidth]{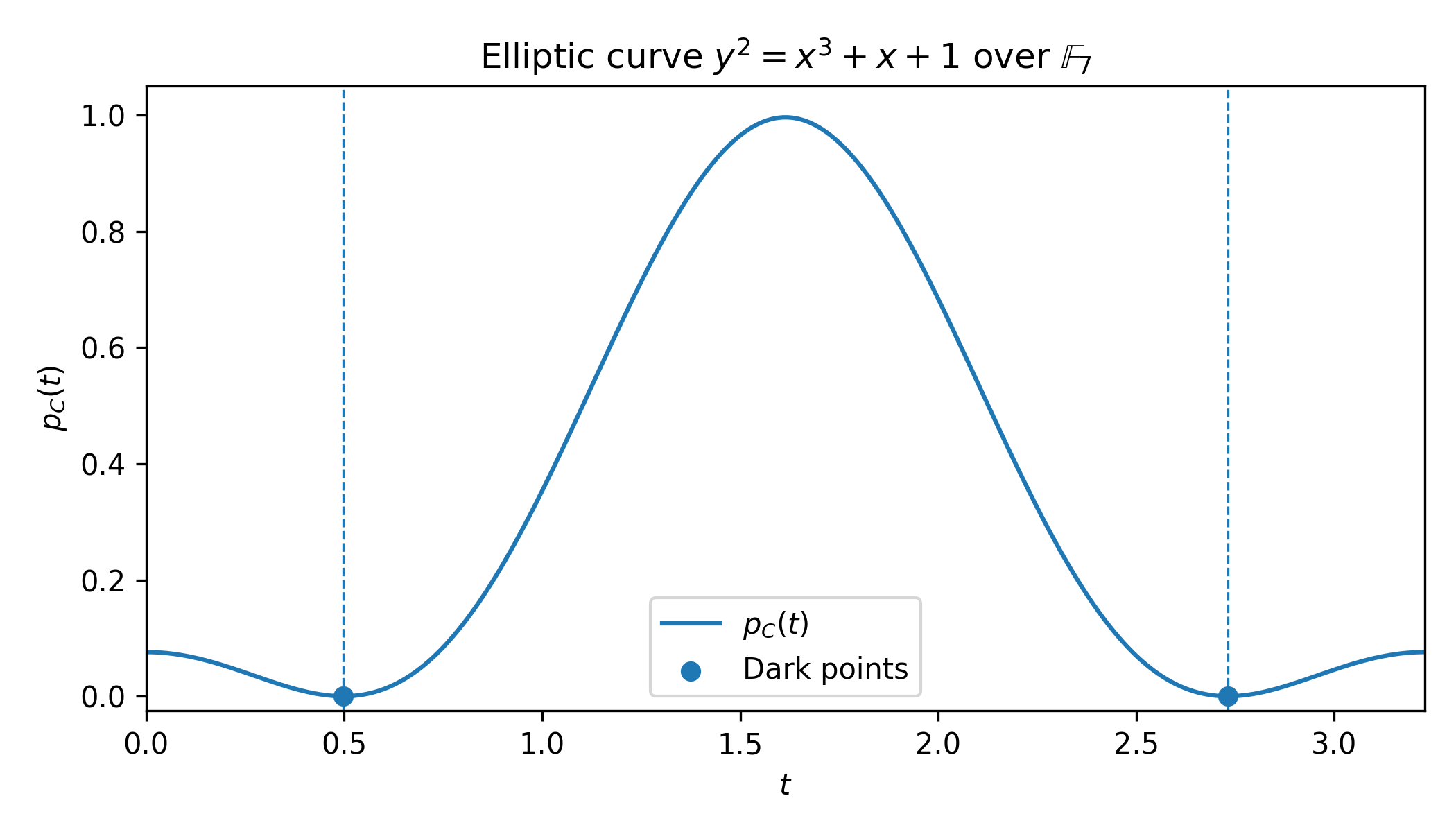}
 \caption{Detection probability for the elliptic curve $y^2=x^3+x+1$ over $\mathbb F_7$. The two dark points within one period correspond to the zeros of the numerator of the curve's zeta function on the critical circle $|u|=7^{-1/2}$.}
 \label{fig:ellipticF7}
\end{figure}

Consider $C:y^2=x^3+x+1$ over $\mathbb F_7$. The curve is nonsingular since $4+27\not\equiv0\pmod 7$. Its affine points are $(0,1)$, $(0,6)$, $(2,2)$ and $(2,5)$. Including the point at infinity gives $N_1=5$, $a=3$, and
\begin{equation}
 P_C(u)=1-3u+7u^2.\label{eq:curve10}
\end{equation}
The Frobenius eigenvalues are $(3\pm i\sqrt{19})/2$, of modulus $\sqrt7$. The detector and probability are
\begin{align}
 |D_C\rangle&=\frac{\sqrt7|0\rangle-3|1\rangle+\sqrt7|2\rangle}{\sqrt{23}},\label{eq:curve11}
\\
 p_C(t)&=\frac{(2\sqrt7\cos(t\log7)-3)^2}{69}.\label{eq:curve12}
\end{align}
The two dark phases are $\theta=\pm\arccos[3/(2\sqrt7)]$ modulo $2\pi$. The point count fixes the detector, while the reference dynamics depends only on the field size. Figure~\ref{fig:ellipticF7} shows the two dark points within one period.

\subsection{Quantum circuit implementation}
The elliptic-curve detector can be implemented with two qubits by encoding the qutrit basis as $|00\rangle,|01\rangle,|10\rangle$. Let $U_S$ prepare the uniform superposition of these three states and $U_D$ prepare $|D_C\rangle$. With $\theta=t\log q$ and $P(\phi)=\operatorname{diag}(1,e^{i\phi})$, the reference evolution is implemented on this subspace by $P(-2\theta)\otimes P(-\theta)$. The circuit is
\begin{equation}
 |00\rangle\xrightarrow{U_S}\xrightarrow{P(-2\theta)\otimes P(-\theta)}
 \xrightarrow{U_D^\dagger}\text{measure}.\label{eq:curve-circuit}
\end{equation}
Measuring both qubits in the computational basis yields
\begin{equation}
 p_{00}(t)=\frac{(2\sqrt q\cos\theta-a)^2}{3(2q+a^2)}.\label{eq:curve-prob}
\end{equation}
For $q=7$ and $a=3$, this reproduces Fig.~\ref{fig:ellipticF7}, with dark points at $t\simeq0.49745$ and $2.73146$ in the first period. The reference circuit depends only on $q$, while the arithmetic information enters through the detector preparation angles. Thus the Hasse bound has an operational realization as the existence of a zero-probability measurement outcome for some real $t$.

The elementary gate decomposition is given in Appendix~\ref{app:finite-circuit}.

\section{Conclusions and outlook}
It is useful to distinguish the present approach from earlier spectral proposals. In the Hilbert--P\'olya program the zeros are sought as eigenvalues of a self-adjoint operator. The Berry--Keating approach \cite{BerryKeating} relates the semiclassical counting of states of the $xp$ dynamics to the smooth counting function of the zeros, whereas Connes's construction \cite{Connes} interprets the zeros through an absorption spectrum in an arithmetic dynamical setting. In the Landau-level model of Ref.~\cite{SierraTownsend}, the magnetic dynamics provides a realization of $xp$ and its semiclassical counting. Here, by contrast, the reference spectrum is continuous and independent of the arithmetic function. The zeros are nodes of the spectral measure of an explicitly specified normalizable detector, and changing the detector changes the arithmetic function without changing the reference Hamiltonian. This operational notion of silence is distinct from missing states in a spectral counting function. Unlike the regularized cancellation amplitude of Ref.~\cite{QRH}, the present elementary detectors reproduce the original critical-line zeros exactly. The finite-dimensional extension further realizes the Hasse bound through dark measurement outcomes of a two-qubit circuit.

The quantum Hall realization translates arithmetic silence into nodes of coherent tunneling into an auxiliary level. The massless Dirac realization in Rindler spacetime extends this measurement approach to relativistic dynamics (Appendix~\ref{app:rindler}). Near a nonextremal horizon, arithmetic detectors could exhibit dark frequencies in their response to Hawking radiation (Appendix~\ref{app:hawking}), rather than missing frequencies in the radiation itself. The connection with modular dynamics also suggests a possible link to quantum entanglement across horizons.

Berry's phrase ``There is music in the primes'' evokes the spectral viewpoint. The title ``There is silence in the primes'' expresses a complementary measurement viewpoint: arithmetic zeros emerge through cancellation of the detector response. The dynamics is universal, the measurement is arithmetic, and silence reveals the zeros.

\section*{Acknowledgments}

I thank Jos\'e Ignacio Latorre, Andr\'e LeClair, Giuseppe Mussardo, Agust\'in Sabio, and Jon Merino for helpful discussions. I acknowledge financial support from the Spanish grants PID2024-161474NB-I00, CEX2025-001574-S, and QUITEMAD-CM TEC2024/COM-84.

ChatGPT (OpenAI, GPT-6.2) was used to assist with manuscript preparation, mathematical derivations, and critical assessment of arguments. I reviewed and revised its contributions and take full responsibility for the scientific content of this work.

\appendix
\setcounter{secnumdepth}{2}
\section{Two-channel realization}\label{app:twochannel}
\setcounter{equation}{0}
\renewcommand{\theequation}{A\arabic{equation}}
\renewcommand{\theHequation}{A.\arabic{equation}}
A possible experimental platform for the two-component reference dynamics of the quantum Riemann--Siegel model \cite{QRH} is provided by the Hamiltonian introduced by Bernevig and Zhang in their study of the quantum spin Hall effect \cite{BernevigZhang}. In their spin-conserving model, a strain gradient and spin--orbit coupling generate opposite effective orbital magnetic fields for the two spin orientations, without an external magnetic field. At the Landau-level tuning point their Hamiltonian takes the form
\begin{equation}
 H_{\rm BZ}=\frac{(\mathbf p-e\mathbf A\sigma^z)^2}{2m}.\label{eq:appA1}
\end{equation}
Adding a spin-independent saddle potential $\lambda xy$ and projecting onto the two lowest Landau levels gives, after subtracting their common Landau energy,
\begin{equation}
 H_{\rm eff}=-i\hbar\omega_{\rm eff}\sigma^z
 (X\partial_X+1/2),
 \qquad \omega_{\rm eff}=\lambda\ell_{\rm eff}^2/\hbar,\label{eq:appA2}
\end{equation}
where $\ell_{\rm eff}$ is the magnetic length associated with the magnitude of the effective field. The spin labels and field orientation are chosen so that $[X,Y]=i\ell_{\rm eff}^2\sigma^z$ in the projected space. Restricting to $X>0$ yields the two-channel dilation generator of Ref.~\cite{QRH}. A coherent detector coupling to both spin components could then probe the interference responsible for the regularized Riemann zeros. In particular, a spin-insensitive incoherent sum of transition probabilities would not in general reproduce the required cancellation. The preparation of the correlated spinor modes and the synthesis of the filtered detector remain experimental challenges. This extension is a proposal based on the Bernevig--Zhang reference Hamiltonian, not a realization demonstrated in their work.

\section{Gate decomposition of the two-qubit circuit}
\label{app:finite-circuit}
\setcounter{equation}{0}
\renewcommand{\theequation}{B\arabic{equation}}
\renewcommand{\theHequation}{B.\arabic{equation}}
The preparation unitaries $U_S$ and $U_D$ in Eq.~\eqref{eq:curve-circuit} act on the two-qubit encoding of the elliptic-curve qutrit.
Both preparation unitaries have the same structure: a rotation $R_y(\alpha)$ on the first qubit followed by a rotation $R_y(\beta)$ on the second, controlled on the first qubit being in $|0\rangle$. Here $R_y(\gamma)=e^{-i\gamma\sigma^y/2}$. The angles are
\begin{align}
 \alpha_S&=2\arcsin(1/\sqrt3),&\beta_S&=\pi/2,\label{eq:prepS}
\\
 \alpha_D&=2\arcsin\sqrt{\frac{q}{2q+a^2}},&
 \beta_D&=-2\arctan(a/\sqrt q).\label{eq:prepD}
\end{align}
The controlled rotation can be implemented using two CNOT gates and single-qubit rotations. 
\section{Arithmetic detectors in Rindler spacetime}
\label{app:rindler}
\setcounter{equation}{0}
\renewcommand{\theequation}{C\arabic{equation}}
\renewcommand{\theHequation}{C.\arabic{equation}}
\subsection{Massless Dirac fermions in Rindler spacetime}
\label{app:dirac}
A relativistic realization of the two-channel reference dynamics follows from the massless limit of the Dirac Hamiltonian in Rindler spacetime introduced in Ref.~\cite{SierraRindler}, Eq.~(9.8). In units $\hbar=c=1$, the metric and Hamiltonian are
\begin{equation}
 ds^2=d\rho^2-\rho^2d\phi^2,\qquad
 H_R=-i\sigma^z(\rho\partial_\rho+1/2).\label{eq:appC1}
\end{equation}
The two channels are opposite radial propagation directions (chiralities in the massless two-dimensional theory). Unlike the earlier spectral construction, no arithmetic mirrors are needed.

\subsection{Free chiral dynamics on the full wedge}
\label{app:chiral}
The massless limit of Eq.~(9.8) of Ref.~\cite{SierraRindler} acts on $L^2((0,\infty),d\rho)\otimes\mathbb C^2$. Write $r=\rho/\ell$, $x=\log r$ and $\widetilde\Psi(x)=\sqrt\rho\,\Psi(\rho)$. This unitary transformation gives $-i\sigma^z\partial_x$ on the self-adjoint domain $H^1(\mathbb R,\mathbb C^2)$. In the correlated channel choose
\begin{equation}
 U_t(\rho)=\frac{1}{\sqrt{4\pi\ell}}
 \begin{pmatrix}r^{-1/2+it}\\r^{-1/2-it}\end{pmatrix}.\label{eq:appC2}
\end{equation}
These modes are delta normalized and have eigenvalue $t$. The full wedge has spectral multiplicity two; the correlated channel is a chosen invariant subspace, not the entire spectrum.
For $f(r)=(1+e^r)^{-1}$ or $f(r)=f_\chi(r)=\sum_{n\geq1}\chi(n)e^{-nr}$ with $\chi$ nonprincipal, set
\begin{equation}
 D_f(\rho)=\frac{1}{\sqrt{2\ell}\N_f}
 \begin{pmatrix}\overline{f(r)}\\r^{-1}\overline{f(1/r)}\end{pmatrix},
 \quad \N_f^2=\int_0^\infty |f(r)|^2dr.\label{eq:appC3}
\end{equation}
The inversion is unitary in $L^2(dr)$, so $D_f$ has unit norm. For eta, $\N_f^2=\log2-1/2$. For a nonprincipal character, the periodic sum has zero mean, hence $f_\chi$ is bounded at the origin and decays exponentially at infinity. Changing variables $r\mapsto1/r$ in the second component gives
\begin{equation}
 \langle D_f|U_t\rangle=\frac{1}{\sqrt{2\pi}\N_f}
 \int_0^\infty f(r)r^{s-1}dr,
 \quad s=1/2+it.\label{eq:appC4}
\end{equation}
The integral is $\Gamma(s)\eta(s)$ or $\Gamma(s)L(s,\chi)$, respectively. In logarithmic coordinates the detector is $(\overline{h(x)},\overline{h(-x)})^T/(\sqrt2\N_f)$, where $h(x)=e^{x/2}f(e^x)$. The detector belongs to the correlated channel; the orthogonal channel is not used to identify arithmetic zeros.

\subsection{Coherent fermionic readout}
\label{app:readout}
As in the Landau realization, an auxiliary fermionic level $d$ couples coherently to the normalized spinor detector through
\begin{equation}
 H_{\rm int}=\lambda d^\dagger b_D+\overline\lambda b_D^\dagger d,
 \qquad b_D=\int_0^\infty D^\dagger(\rho)\widehat\Psi(\rho)\,d\rho.\label{eq:appC5}
\end{equation}
The on-shell matrix element $\lambda\langle D|U_t\rangle$ vanishes at the arithmetic dark points. The coupling requires coherence between the two chiral components; the actual response also depends on the field state and its occupations.

\subsection{Near-horizon Dirac dynamics}
\label{app:horizon}
For a Schwarzschild black hole of mass $M$, in units $G=\hbar=c=k_B=1$,
\begin{equation}
 \begin{aligned} ds^2&=-f(R)dT^2+f(R)^{-1}dR^2+R^2d\Omega^2,\\ f(R)&=1-2M/R.\end{aligned}\label{eq:appC6}
\end{equation}
The proper distance from the horizon is $\rho\simeq\sqrt{8M(R-2M)}$. To leading order in $\rho/M$,
\begin{equation}
 ds^2\simeq-\kappa^2\rho^2dT^2+d\rho^2+(2M)^2d\Omega^2,
 \qquad \kappa=1/(4M).\label{eq:appC7}
\end{equation}
The radial metric is Rindler with boost time $\phi=\kappa T$. More generally this is the local radial form near a static nonextremal horizon. For the radial massless Dirac equation, choose the orthonormal coframe $e^{\hat 0}=\kappa\rho\,dT$, $e^{\hat 1}=d\rho$. The spin connection contributes $1/(2\rho)$ to the radial derivative. With a choice of gamma matrices such that the radial velocity matrix is $\sigma^z$, the equation is
\begin{equation}
 i\partial_T\Psi=-i\kappa\sigma^z(\rho\partial_\rho+1/2)\Psi.\label{eq:appC8}
\end{equation}
Here the radial spinor is normalized with measure $d\rho$ after the usual spherical reduction. Angular terms in a fixed partial wave are multiplied by the lapse $\kappa\rho$ and are subleading at the horizon. With $p_\rho=-i\partial_\rho$, the leading Hamiltonian is therefore
\begin{equation}
 H_{\rm BH}=\frac{\kappa}{2}\sigma^z(\rho p_\rho+p_\rho\rho)=\kappa H_R.\label{eq:appC9}
\end{equation}
The Killing frequency is $\omega=\kappa t$; it is not the local proper frequency of a static observer. The full-wedge modes are an idealization of the near-horizon region, not exact global Schwarzschild modes.

\subsection{Arithmetic detectors of Hawking radiation}
\label{app:hawking}
The Hawking temperature is $T_H=\kappa/(2\pi)$ \cite{Hawking}. For positive Killing frequency $\omega$, the outgoing fermionic near-horizon channel in the Unruh state has thermal occupation $n_F(\omega)=(e^{2\pi\omega/\kappa}+1)^{-1}$. To avoid assuming coherence between independently occupied incoming and outgoing channels, consider a single outgoing channel with delta-normalized radial modes $u_t(\rho)=r^{-1/2+it}/\sqrt{2\pi\ell}$ and normalized detector $D_f^{\rm out}(\rho)=\overline{f(r)}/(\sqrt\ell\N_f)$, where $r=\rho/\ell$. Its amplitude is the Mellin transform derived above. For an initially empty auxiliary fermionic level of energy $\omega$, the stationary weak-coupling absorption rate in this ideal channel is
\begin{equation}
 \mathcal R_f(\omega)=\frac{2\pi|\lambda|^2}{\kappa}\,
 n_F(\omega)|\langle D_f^{\rm out}|u_{\omega/\kappa}\rangle|^2.\label{eq:appC10}
\end{equation}
The factor $1/\kappa$ converts the spectral measure from $t$ to Killing frequency. Thus, with $s=1/2+i\omega/\kappa$,
\begin{align}
 \mathcal R_\eta(\omega)&=\frac{|\lambda|^2}{\kappa\N_f^2}
 \frac{|\Gamma(s)(1-2^{1-s})\zeta(s)|^2}{e^{2\pi\omega/\kappa}+1},\label{eq:appC11}
\\
 \mathcal R_\chi(\omega)&=\frac{|\lambda|^2}{\kappa\N_f^2}
 \frac{|\Gamma(s)L(s,\chi)|^2}{e^{2\pi\omega/\kappa}+1}.\label{eq:appC12}
\end{align}
The ideal response vanishes at $\omega_n=\kappa t_n$ for positive critical-line zero ordinates $t_n$. These are detector-dependent nodes, not missing frequencies of the Hawking spectrum itself. Propagation to infinity introduces greybody factors; a scalar transmission factor preserves a node, whereas mode mixing or changes to the coherent profile need not. A finite near-horizon region requires truncation of the detector, which generally rounds exact nodes, as does finite energy resolution. The thermal suppression is severe: at the first Riemann zero, $t_1\simeq14.1347$, $n_F\simeq2.7\times10^{-39}$, in addition to the gamma attenuation. Controlled excitations in analogue horizons may therefore be more promising than spontaneous Hawking radiation.

\subsection{Arithmetic detectors and modular flow}
\label{app:modular}
The boost generator also governs the modular flow of the Minkowski vacuum restricted to a Rindler wedge \cite{BW}. According to the Bisognano--Wichmann theorem, the modular dynamics is generated by Lorentz boosts with a normalization factor of $2\pi$. In the corresponding one-particle representation, with an appropriate convention for the orientation of the modular flow, the modular generator is therefore
\begin{equation}
 K_R^{(1)}=2\pi H_R.\label{eq:appC13}
\end{equation}
The arithmetic detector can thus be regarded as a selective probe of this one-particle modular dynamics. To make this connection explicit, consider its autocorrelation function under modular evolution,
\begin{equation}
 \begin{aligned}
 G_f(\tau)&=\langle D_f|e^{-i\tau K_R^{(1)}}|D_f\rangle\\
 &=\int_{\mathbb R}dt\,\rho_f(t)e^{-2\pi it\tau},
 \end{aligned}\label{eq:appC14}
\end{equation}
where $\rho_f(t)=|\langle D_f|U_t\rangle|^2$ is the spectral density in the correlated channel. Its Fourier transform yields the modular spectral density
\begin{equation}
 \begin{aligned}
 \rho_f^{\rm mod}(\nu)&=\frac{1}{2\pi}\int_{\mathbb R}d\tau\,e^{i\nu\tau}G_f(\tau)\\
 &=\frac{1}{2\pi}\rho_f\left(\frac{\nu}{2\pi}\right).
 \end{aligned}\label{eq:appC15}
\end{equation}
The arithmetic zeros consequently appear as dark frequencies $\nu_n=2\pi t_n$ of the detector response to modular evolution, rather than as missing eigenvalues of the modular generator itself. This autocorrelation is a one-particle matrix element, not a vacuum expectation value of a local field observable.

Since Rindler geometry also describes the leading near-horizon geometry of a nonextremal black hole, this observation suggests a possible application of arithmetic detectors as selective probes of near-horizon modular dynamics and its relation to entanglement. Whether such detectors can access information about the microscopic degrees of freedom responsible for black-hole entropy remains an open question.

\end{document}